\PassOptionsToPackage{table,xcdraw}{xcolor}
\documentclass[conference,compsoc]{IEEEtranX}

\usepackage[nocompress]{cite}

\usepackage[%
    inlinecomments,  
    enforcepagenumbers, 
]{teamusec}

\usepackage{tabularx,multirow,multicol}
\usepackage{graphicx}
\usepackage{booktabs}
\usepackage[nointegrals]{wasysym}
\usepackage{pifont}
\usepackage{tikz}
\usepackage{amsmath}
\usepackage{color, colortbl}
\usepackage{csquotes}
\usepackage{kotex}
\usepackage{xurl}

\newcommand{\contextquote}[2][]{{{\emph{``{#2}''}\,---\,#1}}}

\begin{document}

\date{}

\title{Exploring The Industry Transition To Post-Quantum Cryptography}

\author{
\IEEEauthorblockN{Ivana Singr Trummov\'{a}\IEEEauthorrefmark{1},
Kay Friedrich\IEEEauthorrefmark{2},
Juliane Schm\"{u}ser\IEEEauthorrefmark{2},
Filip Kresl\IEEEauthorrefmark{1},
Sascha Fahl\IEEEauthorrefmark{2},
Jonas Hielscher\IEEEauthorrefmark{2}}
\IEEEauthorblockA{\IEEEauthorrefmark{1}Czech Technical University in Prague, Prague, Czech Republic\\
trummiva@fit.cvut.cz, kreslfil@cvut.cz}
\IEEEauthorblockA{\IEEEauthorrefmark{2}CISPA Helmholtz Center for Information Security, Saarbr\"{u}cken, Germany\\
\{kay.friedrich, juliane.schmueser, jonas.hielscher\}@cispa.de, fahl@cispa.de}
}

\maketitle
\thispagestyle{plain}
\pagestyle{plain}

\begin{abstract}
Millions of digital systems must transition from traditional public-key cryptography to post-quantum cryptography (PQC). Driven by the threat that data encrypted with traditional cryptography today can be harvested and decrypted once sufficiently powerful quantum computers exist, governments and standardization bodies have set hard deadlines for this shift, putting time pressure on the transition: NIST in the U.S. finalized the first PQC standards (ML-KEM, ML-DSA, SLH-DSA) in 2024 and the NSA’s CNSA 2.0 timeline requires exclusive use of PQC by 2033. Yet it remains unclear how organizations actually experience and navigate this transition in practice. The security community lacks an understanding of what drives organizations’ timelines, which obstacles slow them down, and how they decide between conflicting approaches. To address this critical gap in the security literature, we conducted 20 semi-structured interviews with IT security professionals and managers from eight countries in Europe and North America, working in private and public organizations from small startups to large corporations. We analyzed the interviews using thematic analysis. We report in-depth qualitative insights into motivations, decision-making processes, and sentiments. While some organizations are already finished or close to finishing, others are just starting with internal discussions. Our participants mentioned a comprehensive cryptographic inventory as the main technical facilitator for a swift transition. Other enabling factors include management buy-in, clear regulations, and support for PQC in third-party dependencies. We found that the migration brings benefits regardless of the quantum threat, including a clear cryptographic overview and an opportunity to clear technical debt. However, our participants described their PQC transition as more complex than any prior cryptographic migration they had been part of. Based on our findings, we recommend best practices and lessons learned to facilitate and ease the transition: for organizations, start with a cryptographic inventory; for regulators, provide structured, actionable guidance; for educators, address misconceptions.
\end{abstract}

\maketitle 

\section{Introduction}
\label{sec:introduction}
 
Quantum computers that can break crucial present-day cryptography are coming, or at least governments around the world are betting on it.
On a sufficiently large quantum computer, Shor's algorithm breaks virtually all public-key cryptography in use today~\cite{shor1994algorithms}.
Experts put the probability of its arrival within the next ten years at 28\% to 49\% on average~\cite{gri-qttr-2025}, and ``store now, decrypt later'' attacks make the threat relevant today~\cite{mosca2018cybersecurity}.
With the first post-quantum cryptography standards published by NIST~\cite{ML-KEM, ML-DSA, SLH-DSA} and timelines set by regulators (e.g., CNSA~2.0~\cite{cnsa2}, the EU Roadmap~\cite{eu-roadmap}, and NIST's plan to disallow quantum-vulnerable algorithms after 2035~\cite{nist-ir-8547}), a significant part of industry commenced the transition to PQC.
 
However, this process is not a straightforward drop-in replacement.
Post-quantum keys and signatures are larger, the new algorithms had less time to be analyzed, candidates have been broken~\cite{beullens2022breaking, castryck2023efficient}, agencies disagree on whether to combine them with classical schemes~\cite{eu-joint-statement, cnsa2}, and libraries are still maturing~\cite{conf/usec/toruan26, conf/ase/yuan2026}.
Security and IT teams who have to migrate the cryptography in their organizations have to accomplish multiple tasks:
Find out which cryptography they actually use, persuade management to reserve the budget for the transition, coordinate multiple stakeholders, educate themselves and others, all while the business stays fully operational.
Previous cryptographic transitions took 10 to 20 years~\cite{nist-ir-8547}, and this one affects all uses of public-key cryptography at once.
 
Prior work has mostly examined this transition from the outside.
Measurements show that PQC deployment is driven by large infrastructure providers while many others lag behind~\cite{conf/imc/wickramasinghe2026, conf/qce/sowa2024, conf/ase/yuan2026}, but cannot reveal the organizational process behind it.
Transition frameworks prescribe steps such as building a cryptographic inventory and planning a roadmap~\cite{journal/nature/joseph2022, journal/ieeeaccess/hasan2024, journal/ieee/nather2024}, yet their practical feasibility remains in question~\cite{workshop/magics/nzetchuen2026}.
Human-factors work has studied PQC misconceptions~\cite{conf/eurousec/kunde2024}, training needs and adoption drivers~\cite{ssrn/okunola2025, conf/cars/zimmermann2025}, and cryptographic updates in general~\cite{conf/usenix/krause2025}.
How organizations actually carry out the transition remains unexplored.
Right now standards are published and deadlines are set, but most organizations still undertake the necessary changes.
This timing allows us to capture insights into transitions as they happen and pass lessons on to those who have yet to start, as well as to inform future transitions.
To address this gap in the literature, we ask the following research questions:
 
\begin{description}
  \item[RQ1:] \textit{What does the transition to PQC look like in organizations?}
  \item[RQ2:] \textit{Which factors influence the PQC transition process, specifically facilitators and barriers?}

  \item[RQ3:] \textit{What are the security side effects of transitioning to PQC?}
\end{description}
 
To answer these questions, we conducted 20 semi-structured interviews between November 2025 and March 2026 with industry experts from eight countries in Europe and North America who are involved in their organizations' PQC transitions, and analyzed the interviews using thematic analysis.

\noindent
\textbf{Findings:}
Most participants described transitions to PQC as driven less by IT-security teams than by management and regulations, and often pushed by motivated individual employees.
They named cryptographic inventories the essential first step, and tidying up and gaining a clear overview of their cryptographic infrastructure the biggest benefit.
Standards and regulations were key drivers, but delayed standards and conflicting regulations caused uncertainty.
Misconceptions, such as confusing post-quantum cryptography with quantum cryptography, and technical constraints further slow the process (cf. §\ref{ssec:technical-background}).
Beyond quantum resistance, participants valued moving towards cryptographic agility and using the attention around PQC for overdue cleanup.
While our participants want ``to quietly do it,'' many described the PQC transition as the most complex cryptographic transition to date.
Some doubt it will ever be completed, which leaves us to argue that ``done'' is not a date but rather an ongoing state of readiness for the next transition.

\noindent
\textbf{Contributions:}

\begin{itemize}
    \item We provide cross-organizational insights of PQC transitions \emph{as they unfold}.
    \item We explain who drives the transition: champions initiate, management authorizes, and regulation and clients legitimize. We show that the goal of a quiet transition depends on loud advocacy and derive the concept of what we call ``crypto agility champions.''
    \item We show that regulation and client demand substitute for an uncertain threat as the source of urgency. We also show how conflicting regulation and misconceptions propagate into organizations' technical decisions.
    \item We show that participants justify the transition by side effects that hold regardless of the quantum threat. 
    \item We find that none of our participants mentioned following a transition framework and that participants doubt the transition has an end.
    From this, we derive recommendations for organizations, regulators, and educators that treat cryptographic agility as the goal.
\end{itemize}
\section{Background}
\label{sec:background}
We provide background on PQC's technical foundations, standards, and regulations.

\subsection{Technical Background}
\label{ssec:technical-background}
Classical public-key cryptography relies on integer factorization and discrete logarithms, which Shor's algorithm efficiently solves on a sufficiently large quantum computer~\cite{shor1994algorithms}, whereas Grover's algorithm affects symmetric primitives far less~\cite{grover1996fast}. Although no cryptographically relevant quantum computer is publicly known, “store now, decrypt later” attacks already threaten long-lived data~\cite{mosca2018cybersecurity}.
We focus on PQC, not ``quantum cryptography'', which uses quantum effects themselves to secure data.
\boldparagraph{Algorithm Families}
Post-quantum schemes rely on mathematical problems believed to be hard even for quantum computers and are categorized as lattice-based, hash-based, code-based, multivariate, or isogeny-based, among others~\cite{bernstein2017post}. 
Many are newer and less studied than classical schemes.
In 2022, an isogeny-based NIST candidate was broken within minutes on a classical CPU core~\cite{castryck2023efficient}.
\boldparagraph{Size and Performance Overhead}
NIST PQC keys and signatures reach up to several kilobytes, and hash-based signatures tens of kilobytes, far exceeding RSA and elliptic-curve signatures~\cite{ML-KEM, ML-DSA, SLH-DSA}. 
Protocols and data formats that assume fixed field sizes must therefore change~\cite{journal/nature/joseph2022}. 
In TLS, post-quantum key exchange has not significantly increased handshake latency~\cite{conf/imc/wickramasinghe2026}.
\boldparagraph{Approaches to Transition}
Hybrid schemes combine post-quantum and classical algorithms.
If implemented correctly, their security is lower-bounded by the stronger of the two. 
Transition order matters: key exchange is already exposed to “store now, decrypt later” attacks, whereas forging signatures requires a quantum computer at attack time. 
A cryptographic inventory records where public-key cryptography is used within an organization's infrastructure and products. Crypto-agile systems can switch algorithms quickly and cheaply if an algorithm is broken~\cite{journal/nature/joseph2022}.

\subsection{PQC Standardization \& Regulations}
\label{ssec:background-standards}
\begin{figure*}[htb]
    \centering
    \small
    \includegraphics[width=\textwidth]{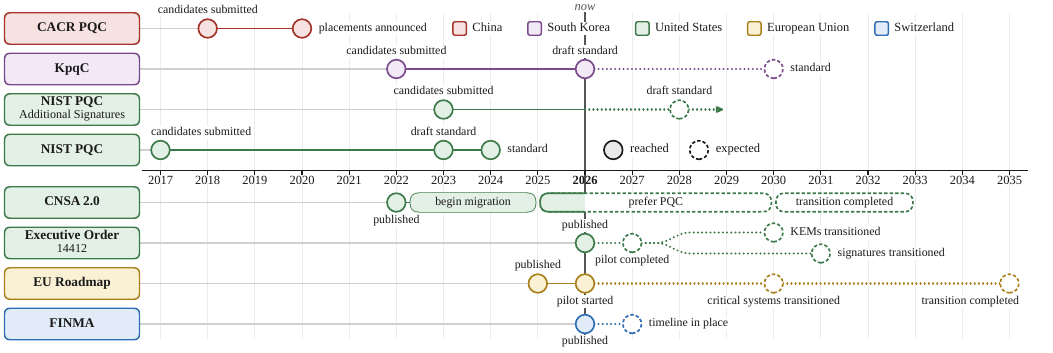}
    \caption[]{Timelines of PQC standardization (top) and regulation (bottom), colored by jurisdiction. Solid and dashed markers show reached and expected milestones, respectively; the vertical line marks 2026.} \label{fig:timelines_regs}
\end{figure*}

We describe the four PQC standardization processes our participants referred to and the PQC regulations and guidelines that applied to them (Figure~\ref{fig:timelines_regs}).

\boldparagraph{NIST PQC \& PQC Additional Signatures}
NIST PQC's call for proposals ran from December 2016 to November 2017~\cite{nist-pqc-call}. After three elimination rounds and published drafts in 2023, NIST finalized ML-KEM~\cite{ML-KEM} for key encapsulation and ML-DSA~\cite{ML-DSA} and SLH-DSA~\cite{SLH-DSA} for signatures in 2024, recommending that organizations begin the transition~\cite{nist-pqc-timeline}.
In September 2022, NIST called for additional general-purpose signature schemes not based on structured lattices, with short signatures and fast verification, due June 2023~\cite{nist-as-call}.
Nine third-round candidates, announced in May 2026, face about two more years of evaluation~\cite{nist-as-round-3}.
Both processes accepted international submissions~\cite{nist-pqc-reqs}, and the EU encouraged EU-funded researchers to participate while striving for European and international PQC standards~\cite{eu-pqc-roadmap}.
\boldparagraph{KpqC}
Korea's national KpqC competition, conducted by the KpqC research group, required submissions to be led by Korean citizens. After a 2021 call, 16 candidates entered the first round in 2022~\cite{kpqc-call}. Two KEM and two signature winners (AIMer, HAETAE, NTRU+, SMAUG-T) were announced in 2025~\cite{kpqc-smaug-haetae}, with specifications published in early 2026~\cite{kpqc-specs}. Corresponding Korean standards are planned by 2030~\cite{kpqc-standard}.
\boldparagraph{CACR PQC}
In 2018, the Chinese Association for Cryptologic Research (CACR) began a members-only national cryptographic algorithm design competition~\cite{cacr-call}, announcing three winners (LAC.PKE, Aigis-enc, and Aigis-sig), four second-place and seven third-place winners in 2020~\cite{cacr-winners}. Their status as official standards is not publicly known.
\boldparagraph{US regulations}
The NSA's 2022 commercial national security algorithm suite (CNSA 2.0) asks national security system owners, operators, and vendors to add and test NIST-standardized PQC algorithms from 2022 to 2024, prefer them by default from 2025 to 2030, and use them exclusively in 2030 for networking and software signing and in 2033 for everything else~\cite{cnsa2}.
A 2026 executive order accelerated the transition, requiring US agencies to complete pilot transitions in 2027 and adopt PQC KEMs by 2030 and signatures by 2031, and requiring federal contractors to comply with NIST's PQC standards starting in 2030~\cite{exec-14412}.
\boldparagraph{EU regulations}
Following a 2024 European Commission recommendation that encourages hybrid schemes~\cite{eu-pqc-roadmap}, the NIS cooperation group's 2025 PQC roadmap foresees pilot transitions in 2026, transitioning high- and medium-risk systems by 2030, and low-risk systems by 2035~\cite{eu-roadmap}. 
The non-binding roadmap is relevant to EU regulations that apply to our participants:
DORA (published 2022, applies from 2025) calls for standards-based encryption in the financial sector~\cite{dora}, and the Cyber Resilience Act (published 2024, applies from 2027) requires state-of-the-art cryptography~\cite{cra}, while the NIS2 directive (2025) mandates a cryptographic strategy~\cite{nis2}.
\boldparagraph{Other regulations}
UN regulation R155 on vehicle cyber security management calls for cryptography following ``consensus standards''~\cite{unece}.
Finally, in 2026, the Swiss financial regulator, FINMA, advised the financial sector to develop PQC transition roadmaps by mid-2027~\cite{finma}.
\section{Related Work}
\label{sec:related-work}
 
We discuss related work on how cryptography moves from research and standards into products and organizations, prior work on the transition to PQC, and work on cryptographic agility.
 
\subsection{From Research and Standards to Products}
Bringing cryptography into practice involves many steps and stakeholders.
Fischer et al.~\cite{conf/usenix/fischer2024} interviewed experts on how cryptographic research finds its way into end-user products and identified challenges such as miscommunication among stakeholders and misaligned goals.
Once research has become a standard, implementing it well relies on reference implementations and test vectors, as Huaman et al.~\cite{conf/usenix/huaman2024} found.
Standardization also directs the community's attention: Trummov{\'a} et al.~\cite{conf/ccs/trummova2025} found that standardization competitions serve as focal points, drawing attention and engagement to specific areas.
Within organizations, Haney et al.~\cite{haney2018mindsets, haney2018nistir8241} interviewed organizations that develop cryptographic products, found a security mindset grounded in strong organizational security culture and deep expertise, and documented how these organizations perceive NIST standards and validation programs.
Beyond organizational culture, individuals can drive security within organizations: security champions are employees who promote security within their teams~\cite{gabriel_selecting_2011,beris_employee_2015,jaatun_care_2021,menges_caring_2023}.
However, without support from management and security experts, they struggle to change development practices~\cite{gutfleisch2023security}.

For PQC specifically, the tooling is still maturing: Toruan et al.~\cite{conf/usec/toruan26} found usability limitations in the PQC APIs of cryptographic libraries, and Yuan et al.~\cite{conf/ase/yuan2026} found that PQC adoption in the open-source supply chain accelerated after the NIST standards, while some key libraries still offer their downstream dependents no way to migrate.
 
\subsection{Transition to PQC}
Measurement studies show where PQC is deployed today.
Wickramasinghe et al.~\cite{conf/imc/wickramasinghe2026} found that PQ-TLS deployment in HTTPS is predominantly driven by managed infrastructure providers, while owner-managed domains lag behind, and Sowa et al.~\cite{conf/qce/sowa2024} measured a low adoption rate of PQC in SSH connections.
Such measurements capture the outcome of the transition, but not the organizational process behind it.
A second line of work therefore prescribes how organizations should migrate.
Joseph et al.~\cite{journal/nature/joseph2022} outlined the need for cryptographic inventories, transition roadmaps, and early experimentation with new algorithms while standardization was still underway.
Later, Hasan et al.~\cite{journal/ieeeaccess/hasan2024} built a transition framework, N{\"a}ther et al.~\cite{journal/ieee/nather2024} systematically reviewed transition steps and key stakeholders, and Zimmermann et al.~\cite{conf/cars/zimmermann2025} recommended early adoption incentives from policymakers and cryptographic agility.
All of them identify a cryptographic inventory as a prerequisite~\cite{journal/nature/joseph2022,journal/ieeeaccess/hasan2024,journal/ieee/nather2024,conf/cars/zimmermann2025}, as does practitioner guidance such as the Dutch PQC Migration Handbook, which provides concrete transition steps~\cite{pqc-handbook-2024}.
 
Other work has focused on the people involved in the transition.
Okunola and Litty~\cite{ssrn/okunola2025} found that the transition requires employee training and a top-down commitment of management.
Kunde et al.~\cite{conf/eurousec/kunde2024} explored the misconceptions that security experts have about PQC, and, relatedly, Delgado Rodriguez et al.~\cite{Rodriguez.2026} explored tangible interfaces to explain quantum key distribution to adults.
Looking beyond PQC, Krause et al.~\cite{conf/usenix/krause2025} interviewed experts on cryptographic updates in general. 
Based on prior transitions, they expected this one to be time-consuming and complex, possibly requiring multiple updates as standards evolve.
 
Closest to our work are two recent accounts of the transition within a single organization.
Meta described its transition framework, including prioritization, a cryptographic inventory, handling external dependencies, and maturity levels for tracking progress~\cite{meta-pqc-2026}.
Zelenovic et al.~\cite{zelenovic2026post} reported on a European critical service provider whose discovery phase revealed fragmented ownership of cryptographic assets and a strong dependence on suppliers' roadmaps.

Regarding cryptographic agility, Ott et al.~\cite{ott2019research, ott2023where} argued that cryptographic transition and agility are research challenges rather than implementation details.
Despite this attention, N{\"a}ther et al.~\cite{journal/ieee/nather2026} found that the term lacks a consensus definition and proposed one, which we revisit when discussing the end of the transition (§\ref{sec:discussion}).

\begin{summaryBox}{Our contributions}\
Prior work measures deployment from the outside~\cite{conf/imc/wickramasinghe2026,conf/qce/sowa2024,conf/ase/yuan2026}, prescribes transition steps~\cite{journal/nature/joseph2022,journal/ieeeaccess/hasan2024,journal/ieee/nather2024,pqc-handbook-2024}, or reports on a single organization~\cite{meta-pqc-2026,zelenovic2026post}.
We complement this work in four ways.
(i) Frameworks treat the cryptographic inventory as a prerequisite and present transition as a sequence of steps.
None of our participants mentioned following a framework. 
Instead, they worked on overlapping activities and experienced the inventory as a crucial return of the transition.
(ii) Prior studies identify management commitment and training as necessary~\cite{ssrn/okunola2025} and recommend early adoption incentives and cryptographic agility~\cite{conf/cars/zimmermann2025}.
We explain how commitment is obtained in practice, namely through champions who borrow urgency from regulation and clients, and why agility becomes participants' redefinition of ``done.''
(iii) Based on earlier cryptographic updates, Krause et al.\ expected the move to PQC to be complex~\cite{conf/usenix/krause2025}.
We capture this transition while it happens and identify what makes it different: its breadth across the asymmetric stack, dependency chains between vendors and clients, and less-trusted mathematics.
(iv) Kunde et al.\ documented PQC misconceptions among security experts~\cite{conf/eurousec/kunde2024}.
We show their organizational consequences: misconceptions both inflate and deflate urgency and are exploited commercially.
\end{summaryBox}
\begin{table*}[!h]
\centering
\begin{threeparttable}
\caption{Summary of our participants' demographic information: We report participants' highest degree and field of study, self-reported years of experience with cryptography, country, self-described role, and the sector and size of their organization.}
\label{tab:demographics}
\footnotesize
\rowcolors{2}{}{gray!10}
\begin{tabularx}{\textwidth}{l l >{\raggedright\arraybackslash}X l >{\raggedright\arraybackslash}X >{\raggedright\arraybackslash}X l}
    \showrowcolors
    \toprule
    \textbf{Alias} &
    \textbf{Experience\textsuperscript{$\diamondsuit$}} &
    \textbf{Education} &
    \textbf{Country} &
    \textbf{Role\textsuperscript{$\ast$}} &
    \textbf{Sector} &
    \textbf{Size\textsuperscript{\S}} \\
    \midrule
    P1  & 7       & PhD, Computer Science & USA & Researcher & Academic & N/A \\
    P2  & 5--7    & M.Sc., Computer Science & Germany & Product Owner & Software (OS) & Large \\
    P3  & 15      & PhD, Computer Science & Germany & Security Lead & Automotive & Large \\
    P4  & 4--10   & M.Sc., Psychology, Security Management & Germany & IT Security Consultant & Consulting & Large \\
    P5  & 3--5    & M.Sc., Computer Science & Germany & Security Lead & Logistics & Large \\
    P6  & 0--5    & B.Sc., Computer Science & Czech Rep. & Cybersecurity Specialist & Energy & Large \\
    P7  & 5--6    & M.Sc., Computer Science & Germany & CISO & Manufacturing & Large \\
    P8  & 5       & M.Sc., AI & Spain & Cryptography Engineer/Architect & Defense & Large \\
    P9  & 15      & PhD, Computer Science & Spain & Cryptography Engineer & Software & SME \\
    P10 & 4--10   & PhD, Management\textsuperscript{$\dagger$} & Switzerland & Director & Defense & N/A \\
    P11 & 15      & M.Sc., Mathematics & Czech Rep. & Security Architect/Lead & Banking & SME \\
    P12 & 10      & M.Sc., Business & Czech Rep. & IT Security Consultant & Banking & Large \\
    P13 & 10      & M.Sc., Mathematics & UK & Cryptography Architect & Software & SME \\
    P14 & 15      & PhD, Cryptography & USA & CTO, CISO & Software & Startup \\
    P15 & 0--5    & High School & Canada & Security Lead & Software (OS) & Large \\
    P16 & 25      & M.Sc., Electrical Engineering & USA & Security Architect, PQC Consultant & Consulting & SME \\
    P17 & 30      & PhD, Cryptography & Germany & Cryptography Specialist & Banking & Large \\
    P18 & 20      & PhD, IT Security & Germany & Researcher, PQC Consultant & Energy & Large \\
    P19 & 3--5    & PhD, Electrical Engineering & Spain & Researcher & Consulting & Large \\
    P20 & 20      & M.Sc., Physics / Computer Science, Business & Sweden & Researcher, Cryptography Expert & Telecommunication & Large \\
    \midrule
    \hiderowcolors
    \multicolumn{1}{l}{\textbf{Gender}} & \multicolumn{6}{l}{\textit{Female:} 1, \textit{Male:} 19} \\
    \bottomrule
\end{tabularx}
\begin{tablenotes}
    \footnotesize
    \item \textsuperscript{$\diamondsuit$} Self-described years of experience with cryptography.
    \item \textsuperscript{$\ast$} Self-described role.
    \item \textsuperscript{$\dagger$} M.Sc. in CS.
    \item \textsuperscript{$\S$} SME <= 250 employees < Large~\cite{eu-definition-sme}.
\end{tablenotes}
\end{threeparttable}
\end{table*}

\section{Method}
\label{sec:method}
To explore the real PQC transition process across multiple organizations, we conducted 20 semi-structured interviews with security and IT experts and decision-makers. 
We started the project in early 2025, informed by prior work indicating that knowledge of PQC is not widely shared among security experts~\cite{conf/eurousec/kunde2024} and by other work showing that state-of-the-art security technology faces adoption challenges in organizations~\cite{lassak_why_2024}. 
We conducted the interviews between November 2025 and March 2026. 
For reporting, we follow the transparency guideline for usable security research~\cite{klemmer_transparency_2025}.
Figure~\ref{fig:methods} summarizes our method. We discuss ethics in Appendix~\ref{ethics}.

\subsection{Positionality Statement}
Following Braun \& Clarke~\cite{braun_one_2021,braun_reflecting_2019,clarke_thematic_2015}, we disclose the positionality of the six researchers involved in this project. 
All are EU citizens and reside in European countries. 
They are affiliated with three different European research institutions. 
Three researchers are PhD students in cybersecurity, one is a graduate student in cybersecurity, and two are faculty members in cybersecurity. 
The lead researcher is a trained mathematician with extensive knowledge of cryptography and PQC. 
Five out of six researchers had published in the domain of human factors and cryptography before. 
All PhD students and faculty have extensive experience with interview studies and qualitative data analysis.

\begin{figure}[!h]
    \centering
    \includegraphics[width=\columnwidth]{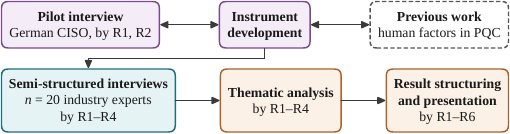}
    \caption{Our method, based on semi-structured interviews with industry experts from Europe and North America.}
    \label{fig:methods}
\end{figure}

\subsection{Instrument Development}
Two researchers developed the interview guide.
The guide's main structure was derived from the research questions, which were informed by prior knowledge of the topic, discussions with cryptographic experts in our professional network, and aligned with the current NIST standardization timeline. 
We discussed it with an experienced postdoctoral researcher, who helped us be more precise in studying people's mental models and offered us guidance.
We then conducted a pilot interview with a German CISO.
We then made only minor changes to the question order, which allowed us to include the pilot interview in our final data set. 
The final interview guide includes an introduction section with questions about demographics, education, and work background. 
Main sections include the preparation discussion of the transition to PQC, the transition process itself, factors influencing the process such as facilitators and barriers, fears and confusion surrounding PQC, information sources and their perceived quality, technical details, and a debriefing. 
The interviews lasted 64 minutes on average.

\subsection{Recruitment}
\textbf{Inclusion Criteria}:
We aimed to recruit security or IT experts or decision-makers responsible for the PQC transition in their organizations.
We deliberately did not specify exact roles, as it was initially unclear which organizational stakeholders were involved. 
Another inclusion criterion was that participants must have been involved in discussions about PQC within their organizations, even if the organizations ultimately decided against adoption. 
Some of our participants self-described their roles as researchers (P1, P18, P19, P20) or consultants (P4, P12, P16, P18); their roles were in an internal research branch or in internal consulting (e.g., advising other departments of the company).
\textbf{Exclusion Criteria}:
We only sought participants who could report on their experiences within an organization, excluding, for example, external consultants or researchers. 
We also excluded recruits who had enough experience in the topic, but only from academia.
\textbf{Recruitment Process}:
Recruiting proved challenging, as potential participants were unsure whether they met the inclusion criteria. 
Some felt they did not have enough to offer during an interview because they had not implemented PQC in their organizations.
Hence, we used a combination of personal networks, LinkedIn advertisements, and snowball sampling to recruit participants. 
Among our initial contacts were European CISOs and cybersecurity researchers who connected us with their contacts. 
We provided an online sign-up tool that allowed participants to schedule an interview slot with us and give their consent to the study.

\subsection{Data Analysis}
We conducted all interviews in English and transcribed them using the offline noScribe\footnote{noScribe on GitHub: \url{https://github.com/kaixxx/noScribe}, accessed \today.} tool for transcription. 
We used Atlas.Ti\footnote{atlas.ti: \url{https://atlasti.com/}, accessed \today.} for the qualitative data analysis process.
Four researchers, three of whom were experienced coders, worked on the data analysis.
We conducted a thematic analysis following Braun \& Clarke~\cite{braun_one_2021,braun_reflecting_2019,clarke_thematic_2015}, utilizing a mix of deductive codes (derived from the interview guide) and inductive codes.
The coding was performed in multiple steps:
(i) The lead coder inductively coded every interview, and one of the three other coders coded the same interviews. 
(ii) After each interview, there were hour-long discussions and merge sessions between the lead coder and the respective other coder, during which the codebooks were merged and all conflicts resolved. 
(iii) The subsequent codebook was then used for coding the next interview. 
(iv) This process was repeated for all interviews.
(v) We created memos alongside the interviews and coding to facilitate later discussions. 
(vi) After the coding was completed, the coders created a tree-like graph mapping all existing codes with additional memos, to identify connections between different themes.
(vii) From this graph, we derived the subsequent subsections for the result presentation.
We did not aim for or claim formal data saturation, in line with reflexive thematic analysis; however, we noticed that the last three interviews yielded few new codes and mostly confirmed existing themes.

\subsection{Limitations}
\label{sec:limitations}
Out of 20 participants, all experienced in IT security, two (P6 and P15) had limited experience in cryptography.
We considered this sufficient, as it reflects the real-world profile of many stakeholders involved in PQC transition. 
However, it may have influenced how participants perceived the technical aspects of the process.
Our research is inherently affected by limitations common to qualitative interview studies - this includes potential over- and under-reporting, self-reporting, recall, social-desirability biases, sampling bias, and limited generalizability \cite{lazar2017methods}.
Our sample of participants may not represent all security experts and decision-makers, but we interviewed a diverse group across organizational roles, types of organizations, and countries of origin. 
Our research includes data from both large organizations and small startups, publicly and privately owned, across various industry types. 
We have interviewed people with diverse backgrounds and roles in their organizations, both on the management and security side. 
However, our sample leans toward organizations already engaged with PQC, and we did not analyze the differences by size or sector.
We only interviewed participants from Europe and North America.
We consider this a reasonable focus for a study of the PQC transition: The main standardization efforts and guidance (e.g., by NIST, BSI, ANSSI, and ENISA) originate in these regions. 
Our findings therefore capture the experiences of organizations already engaging with PQC, and we do not claim that they generalize to other regions, where regulatory environments, resources, and priorities may differ. 
Our participant sample is also biased in terms of gender: 
We interviewed 19 male and 1 female participants, despite trying to recruit more.
\section{Results}
\label{sec:results}
\begin{figure}[htb]
    \centering
    \small
    \includegraphics[width=\columnwidth]{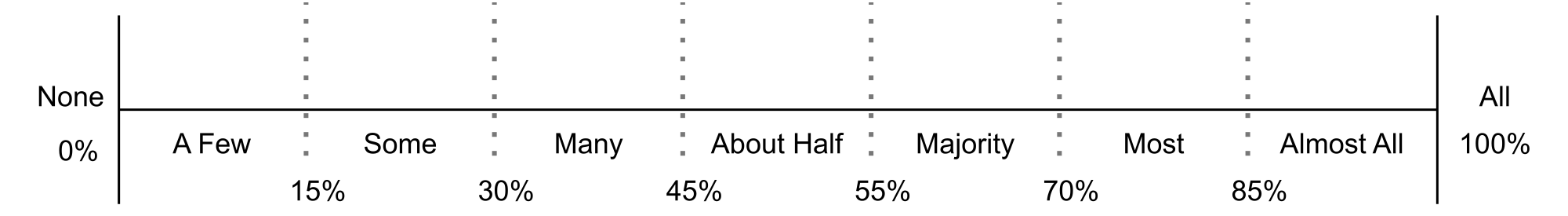}
    \caption[]{Overview of quantifiers and corresponding shares of the 20 participants as used in result reporting.}
    \label{fig:qualifiers}
\end{figure}

In this section, we present the results of our qualitative interview study and data analysis. 
We use the quantifiers shown in Figure~\ref{fig:qualifiers} in our reporting, following prior interview studies in our field~\cite{conf/oakland/amft24, conf/usenix/UsmanHWZ23, conf/oakland/schmueser25}.

\subsection{Participant Demographics}
We present the participants' demographics in Table~\ref{tab:demographics}.
Our 20 participants came from eight countries in Europe and North America and reported up to 30 years of experience with cryptography. Participants with less than 3 years of experience with cryptography reported being experienced in IT security.
Degrees ranged from a high school diploma to a PhD. 
Almost all participants had a technical background, most commonly in computer science, but also in mathematics, cryptography, electrical engineering, or physics. Their roles spanned technical positions (cryptography engineers, architects, researchers), security leadership (security leads, CISOs, a CTO), management, and consulting. 
Only one participant was female (see §\ref{sec:limitations}).

\subsection{The Process of Transition to PQC}
\label{sec:res:migrationToPQC}
To answer RQ1, we describe the key actors, motivations, timelines, steps, and end goals of the transition, and compare it to past cryptographic transitions.
 
\subsubsection{Key Actors}
The transition may seem like a task for cybersecurity professionals. 
However, many of our participants reported that C-level managers were the most important actors, even though their PQC transition knowledge was often limited. 
Security professionals therefore had to ensure that management was ``bought-in'' by educating them and defending the topic's urgency. 
Often, a strongly motivated individual, a ``poster child of PQC'', was needed who initiated or actively pushed the topic further:  \contextquote[P2]{It's constant re-communication of the upcoming risks, essentially. We were calling for more people to help us out for one and a half years before we got somebody approved.}.
 
Clients and vendors were also named as key actors, linking organizations into a chain of dependence: Clients demanded PQC solutions, and vendors sold tools for it.
Almost all participants reported that only a small group within the organization was involved in PQC discussions, and many indicated that fewer than 1\% of employees were actively involved, e.g.,
\contextquote[P16]{It was the technical people first. And then it was, say, the team managers [...]. And then the account people came. They said, hey, our clients ask about PQC. And now finally, [...] I get questions from the higher management levels.}.
 
\subsubsection{Motivations and Threat Models}
Participants were most often worried about company reputation, financial loss, and community trust.
Some added that being targeted was unlikely, and many feared attacks only from state actors.
\contextquote[P2]{while the risk [...] of somebody building a quantum computer that's cryptographically relevant is very low, the potential damage once somebody has one is very, very high}.
Many participants considered ``store now, decrypt later'' important for their case, although some found it unlikely or just a trigger to action. 
Many participants worried about the longevity of their products:
\contextquote[P20]{long-lived devices often live for 15 years. So if you think you have a quantum computer in 15 years, you need to adopt now. Sometimes you cannot update things.}
About half of the participants admitted that their quantum threat model was still forming or somewhat unclear. 
Those with a clearer picture named attacks on authentication, broken signatures, certificate forgery, and side-channel attacks.
 
\subsubsection{Timelines of Transition}
\label{sssec:res-timelines}

\begin{figure*}[!tbp]
    \centering
    \includegraphics[width=\textwidth]{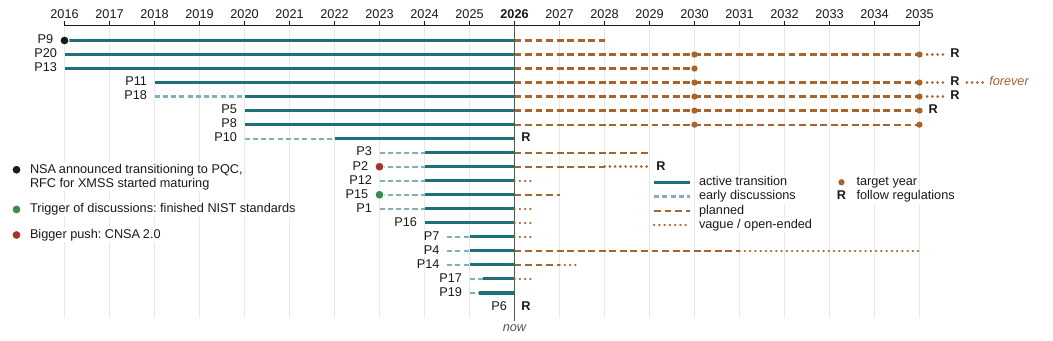}
    \caption{Timelines of the PQC transition as reported by our participants, from the start of the transition (left) to planned dates (right). Participants are sorted by start year.} 
    \label{fig:timelines}
\end{figure*}

Figure~\ref{fig:timelines} shows when our participants' organizations started the transition (including discussions) and when they planned to reach their end goals. 
The earliest start was around 2016.
\contextquote[P9]{Everything probably started back in 2015, 2016, when the first RFC for XMSS started maturing. [...] that was actually when PQC was a little bit more real for the real world, and I was able to take the RFC and port it into our framework.}
Some participants named specific triggers, e.g., the nearly finished NIST standards (2023--2024), or regulations such as CNSA~2.0~\cite{cnsa2}. 
Some of our participants were at the very start, having started less than a year ago.
For their planned timelines (right half), many participants planned to follow regulations (e.g., the EU Roadmap) and migrate the important parts of their systems by 2030, and the rest by 2035. Participants also discussed whether the transition would ever end, given the amount of work and the need to stay crypto-agile in a world of permanent uncertainty.
\contextquote[P11]{I don't think that we will ever finish. [...] I'm not sure that we are able to like every piece of code that we ever developed in the company [...] to translate. So I think, well, it helps us maybe to cut off some code and say, okay, well, this we won't support.}.

\subsubsection{Stages of Transition}
The participants provided us with four types of tasks: information gathering and internal discussions, decision-making, testing, and only then the technical migration itself. 
These tasks did not always occur in chronological order but often overlapped and recurred.

First, information gathering included exchanges within the community, awareness-raising within the organization, and internal discussions. 
Here, getting management to prioritize PQC was crucial: \contextquote[P12]{Unless it's got the support from the top management of the organization and they [...] see the value in this, then it's not going to happen.}.
Some participants reported forming a working group of experts to lead the transition, or creating a job post for a ``transition manager'', e.g., \contextquote[P18]{we established a thing we refer to the PQC task force, which is a community of people mainly from our research branch}.
Another essential step, mentioned by the majority of the participants, was building a cryptography inventory: \contextquote[P8]{First to analyze what are the cryptography that is employed, [...] seeing which of those algorithms [...] are vulnerable to quantum computing, listing them by priority, and then checking how to include post-quantum crypto on a case-by-case basis.}.

Second, decision-making covered algorithms (classical, post-quantum, or hybrid), architecture, and vendor selection or the use of open-source libraries.
Most participants agreed that standard recommendations played an essential role and many stressed that they used (or planned to use) only algorithms standardized by NIST.
Other important factors were trust in the community and the vendor, compatibility, size and space constraints, and sustainable open-source support. A few participants benchmarked libraries to find the best fit.

Next, testing meant trying on a smaller scale, e.g., with a proof of concept, before extending to more protocols: \contextquote[P18]{[we] built proof-of-concept products, experimental versions that are quantum-safe. For example, to demonstrate how they would do a firmware upgrade.}.

Finally, technical migration was the most organization-specific stage. 
It depended on whether the organization was a vendor of quantum-safe solutions or migrated its internal infrastructure and also on systems involved: some participants began with network protocols such as TLS and SSH, where key exchange could be largely solved by updating the software, while embedded or hardware-bound systems were harder due to larger sizes, performance constraints, and dependence on vendors. 
It might include implementing, optimizing, updating protocols, deploying vendor products, changing hardware, deprecating old cryptography, and updating specifications and guidelines, usually while systems remained fully operational (e.g., critical infrastructure). 
\contextquote[P11]{the company cannot stop and just say, okay, now for, I don't know, half a year, year, two years, we will focus on transition to PQC. [...] We will go bankrupt.}.
 
\subsubsection{The End Goals}
Many participants reported the end goal of using only post-quantum cryptography, without hybrid schemes, while some aimed to be quantum-resistant using hybrid schemes.
Many participants named quantum-resistant products as their end goal, not necessarily their internal infrastructure, thereby positioning them as facilitators for other organizations.
Beyond quantum resistance, many of them named crypto-agility:
\contextquote[P9]{[...] to have a functioning system that allows you to [...] type in a new configuration mandate, and as soon as you click that configuration will get propagated, all the keys of your kingdom will be rotated.}.
Further goals included compliance, a usable system, a scheme that everybody trusted, and a ``quiet'' transition that was invisible to most people in the organization, e.g., \contextquote[P3]{The aim is to quietly do this; nothing changes [...] for most people; [...] if you work in a big corporation, security topics are always a nuisance.}.

\subsubsection{Most Complex Cryptographic Transition So Far}
Participants who had been through earlier cryptographic transitions, most often from RSA to ECC, away from SHA-1 or MD5, and from 3DES to AES, compared them to the shift to PQC.
\boldparagraph{Similarities}
Participants saw parallels mainly in the uncertainty about what to do next and in the math behind new schemes being harder to understand:
 \contextquote[P3]{[...] most people still understand RSA because RSA, you can explain to someone who has basic, like, undergrad math, like, in half an hour. But already when we talk about ECC crypto, I can tell you that most people don't understand.}
Some participants compared PQC to the early days of AES and its finite-field mathematics. Other similarities included interoperability issues and the general difficulty of implementing cryptography without mistakes.
\contextquote[P10] {Cryptography is and was all the time hard to understand, hard to implement, easy to make mistakes, and easy to trust the wrong.}.

\boldparagraph{Differences}
The majority of participants found the PQC transition much bigger in scale and complexity than any previous one.
While earlier changes were narrower (e.g., one hash function or key size), PQC touched the entire asymmetric infrastructure across many layers of the stack, resulting in hundreds of small changes. Larger keys and signatures sometimes did not fit protocol payloads, and different algorithms fit different use cases, whereas transitions to ECC or AES were relatively seamless in that regard.
About half of our participants also agreed that the mathematics behind post-quantum schemes was harder to understand:
 \contextquote[P10]{You have to understand it in several layers. [...] why they can be broken by a quantum computer. Then you have to understand what the new schemes are. [...] And then you have to understand which technology you have in place.}.

\begin{keyInsights}{Key Insights: The Process of Transition}
   ~Motivated individuals often initiate the transition, management authorizes it, and regulations and customers legitimize it. 
   Some participants considered being targeted unlikely, but their main concerns were potential damage to their organization's reputation, finances, and community trust. Besides quantum-resistant systems, end goals include compliance, crypto-agility, and keeping the transition ``quiet''. 
   Transitioning to PQC shares characteristics with previous cryptographic changes but is more complex and broader in scope.
\end{keyInsights}
 
\subsection{Facilitators and Barriers}
\label{sec:res:organizationalStructures}
\label{sec:res:facilitators-barriers}
To answer RQ2, we group the factors that facilitate or hinder the transition into organizational structures, standards and regulations, misconceptions, and technical details.

\subsubsection{Organizational Structures Needed for Transition}
To successfully transition, organizations needed knowledgeable personnel, as well as supporting structures and processes.

\boldparagraph{Resources}
Many participants explicitly noted the time required for the transition, with some participants noting the (too) high effort and some more the challenge of even estimating it, e.g., \contextquote[P6]{the company of our size will take about 8 years, maybe to 12 years to migrate.}.
Many participants mentioned a lack of employees with the necessary skills and experience, e.g., \contextquote[P1]{Another source of help that I hope that we have is someone who has gone through this process before. But the reality is that this is brand new.}.
Some participants explicitly mentioned the challenge of getting priority, e.g., \contextquote[P18]{Some people are not convinced that PQC is a thing they should care about. [...]}, and the majority of participants the problem of acquiring internal funding, e.g., \contextquote[P16]{[...] if your company is bleeding money [...] they're not gonna go to PQC.}.

\boldparagraph{Knowledgeable Personnel}
While some participants explained that higher management put the topic on the agenda, e.g., \contextquote[P19]{the head of the company. And then they did the strategic plan for the next three years, [...and one of the topics] was the post-quantum cryptography.},
for half of the participants, it came down to employees with personal interest in PQC, e.g., \contextquote[P15]{my portfolio security architect would not let it go, [...] so I would credit our success to date to her and just her tenacity.}.

\boldparagraph{Missing Structures \& Processes}
Participants named organizational preconditions for a PQC transition and explained how their organizations did not meet them.
Conversely, participants treated a comprehensive cryptographic inventory as the main technical facilitator of a swift transition: the majority named building it an essential step (§\ref{sec:res:migrationToPQC}), and about half named its absence a barrier, e.g., \contextquote[P19]{one of the problems is [..to] know, which keys we are using.}, with
a few naming automation as necessary.
A few participants named traditional IT and security processes, such as a clear overview of applications, updated security guidelines, and open communication about the topic.

\boldparagraph{External Dependencies}
The majority of participants had customers asking for PQC or expected such questions soon: \contextquote[P2]{some of our customers [...] are asking us for a transition. So we do it anyway, yeah.}.
About half of our participants reported depending on external security vendors or open-source communities, e.g., \contextquote[P15]{We just had to wait for them to implement so we could bring it in.}. 
A few participants reported dependencies on upstream software projects, a few on their customers' time frames, and some on hardware changes outside their control, e.g., \contextquote[P13]{[...] especially signing, it requires much more memory [...]. so we need to invest more time into optimization.}.
This was coupled with a critique that \contextquote[P10]{[...] you have a lot of stuff on the market which does not really help you to make the transition.}.

\boldparagraph{Opinions}
Whether an organization transitioned could depend on individuals' opinions, which we coded dozens of times across almost all interviews.
Around half of our participants named management buy-in as a fundamental precondition, sometimes with suggestions on how to achieve it, e.g., \contextquote[P20]{So if you don't adopt, you will not sell any products. That reads much better to higher management.}.
Some participants stated that such approval was missing. A few participants showed understanding for the lack of priority for management: \contextquote[P16]{Is there a choice about something that may or may not happen 10 years from now? And versus, you know, your API has serious issues right today [...]. And PQC is not always top priority.}.
Some participants noted that the current hype around PQC might help push the topic, e.g., \contextquote[P11]{the topics started to be very, very hot in the security bubbles. So, yeah, we just know that we need to [...] do something, otherwise the train will go off and without us.}.

Multiple participants, their colleagues, or management also had ideas why PQC might not be necessary (yet): (i) increasing key sizes of current schemes, (ii) doubting experts' estimates of when quantum computers become a threat, (iii) mitigating with non-PQC cryptography, and (iv) general skepticism about the threat.
One participant stated: \contextquote[P2]{[...] with a company like [ours], it's not necessary. Maybe in the future.}.
Some participants had been confronted with the idea that powerful quantum computers might never become a reality, e.g., \contextquote[P18]{you probably know about the paper about even a dog can factor prime numbers better than a quantum computer. So there's a certain dose of skepticism. And this may also be what challenges the process of securing funding.}.
Many others
were skeptical of the current hype about PQC, e.g., \contextquote[P4]{I feel that sometimes actual risk is overestimated.}.
Opinions also differed on whether the end goal should be hybrid or pure PQC, e.g., \contextquote[P8]{hybrid approaches are really something that always stands. There are people that argue against them [...]. But I think that is, in general, a straightforward way of handling some part of that uncertainty.}.

\subsubsection{Standards and Regulations Are Key Transition Drivers}
\label{sssec:res-regs}
All of our participants referred to standards and regulations, indicating high awareness and importance.
Predominantly, US and EU regulations applied, as well as other national or sector-specific ones, such as UN ECE for automotive products (cf. §\ref{ssec:background-standards}).
For standards, participants most commonly referred to NIST.
Most participants described standards and regulations as facilitators and sources of verified guidance, yet a majority of participants also described how late or conflicting regulations hindered their transition.

\boldparagraph{Standards And Regulations Shape The Transition}
About half of our participants reported that regulations, finalized standards, and news about them were the first to start the transition in their organizations.
They raised interest among non-technical and management stakeholders and led to agreement on the need to transition, independent of the perceived importance of being quantum-safe:
\contextquote[P10]{[...] important, not important, it's here not a question. So we have to do it from that point when it will be part of the regulation. And then it's no doubt about it that we will do it.}.
A majority of participants identified compliance as a key facilitator, both with directly applicable regulations and with customers that required it: \contextquote[P20]{It's a compliance and business decision right now.}.
Regulations also served as a baseline for timelines, with many participants, and almost all who specified a timeline at all, planning to follow the EU roadmap~\cite{eu-roadmap} or the US directive~\cite{cnsa2} (cf. Figure~\ref{fig:timelines}).
For most of our participants, they further guided implementation decisions such as which schemes to adopt and were viewed as trustworthy sources, if sometimes missing practical guidance.

\boldparagraph{Late And Conflicting Standards Cause Uncertainty}
A majority of our participants also described late standards and unclear or conflicting regulations as barriers.
As early PQC adopters, about half had to either wait for standards and implementations, or proceed before standards were finalized:
\contextquote[P2]{TLS, still in draft state. Hybrid certificates, still nowhere close to being finalized. [...] So, essentially, everybody who implements this right now runs the risk of implementing something that they will have to change later on.}.

Some participants struggled with the open wording of regulations, which led to different interpretations:
\contextquote[P18]{If you look at what the CRA says, they say, you got your state of the art cryptography [...], but it is a subjective matter. [...] I know some people from some branches who are trying to whizzle out of it by saying, no, it's not required. And there are other business units who are [...] interpreting it as, yes, PQ is implied.}.
Further problems arose when multiple regulations prescribed conflicting technologies:
\contextquote[P20]{The requirements from CNSA [and the] European Union are like these requirements that you must use hybrids, and you must not use hybrid.}.
Such uncertainty led to hesitancy, contributing to some organizations' tendency to stall.

\subsubsection{Misconceptions Hinder Transition Discussions}
\boldparagraph{PQC Is Complex, Leading To Many Misconceptions}
\contextquote[P4]{I get constantly confused about the names of the new algorithms.}.
The biggest misconception related to the name itself: About half of the participants told us about people not understanding the difference between quantum and post-quantum cryptography.
\contextquote[P10]{it's a huge mix up and that chaos makes the whole transition a little bit more complex.}.
The quantum threat itself was marked as a source of confusion by about half of the participants. Combined with the lack of technical knowledge of stakeholders, mentioned by the majority of participants, this led to unfounded fears, e.g., that all cryptography was equally vulnerable:
\contextquote[P17]{Many people thinking that the quantum computer is going to break all cryptography. That's the biggest misconception.}.
Like AI and LLMs, PQC is an emerging technology that is hard to understand, with many experts unable to explain it simply.

Besides low technical knowledge, some participants were concerned about financially motivated guidance that exploited the sudden need for compliance:
\contextquote[P2]{People seem to assume, for example, that to do post-quantum cryptography, you need a quantum computer. And that impression is also being exploited by people who try to sell quantum key distribution as a defense against attacks by quantum computers.}.
As a consequence, PQC might not be prioritized, the process might be more chaotic than necessary, or organizations might not choose the best tooling.

\boldparagraph{Increased Stakeholder Knowledge Is Seen As Helpful}
The knowledge of key actors, e.g., management, affected whether the process went smoothly.
Most participants reported stakeholders' knowledge to be low, or highly variable within the same organization:
\contextquote[P18]{We have people who are publishing papers about undermining MLDSA through side-channel attacks, on the one hand. And then you have people who are very generally just getting acquainted with the subject.}.
Some participants observed that interest in PQC had grown in recent years, which helped to prioritize it:
\contextquote[P17]{And now more than once a week somebody asks me about PQC. So, yes, there is a quickly increasing understanding that there is a problem.}.
Harvest now, decrypt later was easy to understand and could help prioritize the transition.
While the majority of participants thought it was helpful to understand the mathematics of PQC, e.g., to decide on the best solution in a concrete case, almost all deemed it not necessary:
\contextquote[P11]{There might be one person in the engineering company who is aware and can decide the very specific use cases. But the majority, I don't think they do need to have the biggest detail.}.

\boldparagraph{Information Sources Are Sufficient, But Lack Actionable Guidance}
Public institutions such as NIST and European agencies (ENISA, BSI, NÚKIB), international bodies such as the IACR and the IETF, and research papers were the initial sources for advice for the majority of participants. Conferences, exchange between organizations, blogs, and expert talks were the other most common sources; less frequent were mailing lists, personal connections, social media, books, university courses, and own experiments.
Information was abundant, but its ability to enable the transition remained questionable:
\contextquote[P5]{At the moment, I think there is more information available than needed. [...] We need structured information.}.

\subsubsection{Technical Details Can Be Hard Obstacles}
\label{sssec:technical-obstacles}
Almost all of our participants described open technical challenges as obstacles, and about half reported disagreements on technical details.

\boldparagraph{Unresolved Challenges}
Due to larger keys and signatures (cf. §\ref{ssec:technical-background}), a majority of our participants reported space and performance constraints as important considerations, especially for embedded systems and specialized hardware, where the availability of PQC accelerators was a concern.
About half of our participants encountered or foresaw problems with legacy systems that could not be migrated or protocols that could not accommodate PQC key sizes:
\contextquote[P2]{DNSSEC has this problem. DNS is supposed to fit in a single UDP package, which means MLDSA as a signature format is probably a non-starter.}.
A few participants also worried about side-channel resistance, especially for algorithms using new types of mathematical operations:
\contextquote[P2]{Falcon is based on floating point math. [...] does that introduce side channels, especially timing side channels?}.

\boldparagraph{Disagreements}
About half of our participants said that their organization agreed that the transition was necessary.
Still, opinions differed on architecture, implementations, non-standardized algorithms, and the severity of performance concerns.
Most fundamentally, many participants reported disagreements on hybrid solutions, with both technical and political dimensions:
\contextquote[P4]{My preferred end goal would be to have like a hybrid version running, whereas my project lead would prefer just the PQC ones. [...] So I think the discussion itself already has a political dimension.}.
Overall, participants mostly described these disagreements as healthy and productive rather than serious conflicts.

 \begin{keyInsights}{Key Insights: Facilitators and Barriers}
    ~A lack of supportive organizational structures is a significant barrier to the PQC transition. Standards and regulations are key drivers of the transition, but cause uncertainty through lack of clarity and conflicts between them. The transition is further inhibited by misconceptions and unresolved technical challenges.
\end{keyInsights}

\subsection{Security Side-Effects}
To answer RQ3, we report on the benefits our participants perceived as the side-effects the process of transitioning to PQC brings along.
\subsubsection{Benefits}
\label{sec:res:Benefits}
Although it is unknown whether the quantum threat is imminent, many participants agreed that migrating to PQC was worth it regardless:
 \contextquote[P18]{just like you buy insurance against flooding, which also may not happen, but nevertheless, you pay for it.}.
The biggest benefit was the opportunity to tidy up and create an internal inventory of cryptography, the necessary first step mentioned by the majority of participants, which helped to better understand the infrastructure:
   \contextquote[P8]{I think that inadvertently will make people be more conscious about the cryptography that they're employing.}.
This knowledge allowed organizations to become more agile. Crypto-agility was mentioned by the majority of participants, some marking it as their end goal, i.e., being able to quickly migrate to new algorithms or parameters and deprecate obsolete ones:
      \contextquote[P6]{I think the ultimate goal should be the agility, to be prepared for anything that will happen in the future.}.
Some participants noted that PQC attracted attention and funding that could be used to fix old implementation issues:
 \contextquote[P2]{if you need money to refactor something and clean up your APIs, bundling it with the PQC transition is a good way to get it funded.}.
According to some participants, taking a hard look at one's infrastructure could also reveal vulnerabilities that would otherwise stay undiscovered:
 \contextquote[P9]{We've found folks are able to discover really crazy things that are not related to PQC, but without actually worrying about this, they would have never found.}.
The majority of the participants agreed that discussions around PQC transition helped prepare for future challenges.
About half of the participants discussed how the process had sparked interest in cryptography, giving momentum to other developments:
 \contextquote[P17]{The research in elliptic curves has gotten a big boost thanks to the post-quantum algorithms that are based on isogenies.}.

\subsubsection{Fears And Disadvantages}
\label{sec:res:fears}
About half of the participants admitted that they were not sure quantum computers would ever become reality:
 \contextquote[P17]{[...] in that case, there will be this eternal, I should almost say, Damocles sword hanging over the security community where we just have to do PQC just in case}.
This would mean a more complex infrastructure and an expensive shift without better performance. Many participants named the cost as the biggest disadvantage, with a few expressing that it might feel like placing an enormous bet:
 \contextquote[P16]{If I thought that quantum computers never become a reality, that's a big waste of time or money.}.
This was aggravated by the feeling, voiced by many of our participants, that the transition would take longer and be harder than expected, and by the feeling, voiced by about half, that the community had started too late, which might also cause compliance issues:
 \contextquote[P17]{[...] my fear is that the people who have to do it do not realize how much work it is. And then they will delay the process. And then we get into trouble, which will probably be compliancy trouble, not security trouble, but trouble nonetheless. [...]}.
A few participants worried that the transition had no end: A round three candidate in NIST PQC had already been broken~\cite{beullens2022breaking}, so having to migrate again was possible, which called for cryptographic agility.

New algorithms that had not yet stood the test of time, unlike, say, AES, made people wary. Many participants worried about errors and vulnerabilities sneaking in:
 \contextquote[P4]{We used to have such beautiful, simple solutions with RSA and Diffie-Hellman and elliptic curves. And now we have to select a specific algorithm for each specific use case.}.
Around half of the participants emphasized that the complexity left more room for human error, e.g., in side-channel-secure implementations and configuration.
Many participants also expressed limited trust in new schemes. Asked what would provide greater assurance, one participant answered:
 \contextquote[P20]{Twenty years down the road without any vulnerabilities, major vulnerabilities identified or suspected}.
Around half of the participants worried about migrating to an algorithm that already was or soon might be broken. This could turn into arguments for (even more expensive and complex) hybrid schemes and add to the confusion among stakeholders who decided without sufficient technical knowledge:
 \contextquote[P2]{It is new math, right? So, there's a certain chance that all of this will blow up in our face.}.

 \begin{keyInsights}{Key Insights: Side Effects of Transition}
~The transition to PQC brings positive side effects: Creating the cryptographic inventory, becoming more crypto-agile, getting funding to fix other issues in the process, and preparing for future challenges. Contrarily, the permanent uncertainty is frustrating, the process might not have an end, and the new schemes have not yet stood the test of time.
\end{keyInsights}
\section{Discussion}
\label{sec:discussion}
We discuss our findings in the context of our research questions and related work.
We also examine the implications of the transition to PQC for the future of cryptographic systems, and address barriers that can prevent a successful transition.

\boldparagraph{Transition Frameworks And Practice (RQ1, RQ3)}
Various prior work described the transition as a sequence of steps that starts with a cryptographic inventory~\cite{journal/nature/joseph2022,journal/ieeeaccess/hasan2024,journal/ieee/nather2024,conf/cars/zimmermann2025}.
Although we did not ask about frameworks directly, none of our participants mentioned following such a framework.
Instead, they described overlapping and recurring activities (§\ref{sec:res:migrationToPQC}).
A comparison of existing frameworks~\cite{workshop/magics/nzetchuen2026} likewise concluded that a practically feasible framework is still missing.
Meta's report on its own migration~\cite{meta-pqc-2026} shows that a large organization can build and follow a framework with prioritization and maturity levels.
In our participants' organizations, only a small group of employees worked on the transition, and our data cannot tell whether this explains the difference.
The cryptographic inventory also played a different role than in the frameworks.
For our participants, it was the first step and, so far, the main benefit of the transition (§\ref{sec:res:Benefits}).
Around half of our participants still lacked a clear overview of their cryptographic assets, which matches the fragmented ownership of cryptographic assets found by Zelenovic et al.~\cite{zelenovic2026post} at a European critical service provider.
Cryptographic Bills of Materials (CBOMs), machine-readable inventories of the algorithms, keys, and protocols a system uses, could support this step.
However, B{\"o}gli et al.~\cite{conf/icpc/boegli2026} found that existing tools generate CBOMs inconsistently, so organizations currently have to curate them manually.

\boldparagraph{How Organizations Commit to Transition (RQ1, RQ2)}
Prior work found that the transition requires a top-down commitment of management~\cite{ssrn/okunola2025} and that security champions struggle to change practices without management support~\cite{gutfleisch2023security}.
Our results describe how this support was obtained.
For half of our participants, an employee with a personal interest in PQC raised the topic (§\ref{sec:res:organizationalStructures}), but management decided whether the transition received time and funding (§\ref{sec:res:migrationToPQC}).
To convince management, these employees relied on external arguments.
For about half of our participants, regulations and finalized standards started the transition, and the majority had customers asking for PQC (§\ref{sssec:res-regs}).
Some participants also leveraged the attention on PQC to push the topic, which aligns with Trummov{\'a} et al.'s observation that competitions draw the community's attention to specific areas~\cite{conf/ccs/trummova2025}.
We therefore read the different accounts of who drives the transition as complementary: individuals initiate it, management authorizes it, and regulation and customers legitimize it.
Krause et al. found that cryptographic updates rarely happened without a crypto advocate~\cite{conf/usenix/krause2025}, and Zimmermann et al. recommended adoption incentives from policymakers~\cite{conf/cars/zimmermann2025}.
Our results connect both: in our participants' organizations, regulation was the argument advocates used to obtain management support.

\boldparagraph{What Makes the PQC Transition Different (RQ2)}
Based on earlier cryptographic updates, Krause et al.~\cite{conf/usenix/krause2025} expected the transition to PQC to be time-consuming and complex.
Our participants confirmed this and gave three reasons (§\ref{sec:res:migrationToPQC}, §\ref{sec:res:fears}): the transition affects the whole asymmetric infrastructure instead of a single algorithm, larger keys and signatures do not fit some protocols, and the new mathematics are harder to understand and less trusted.
A fourth reason is the dependency on third parties.
About half of our participants depended on vendors or open-source projects and had to wait for their implementations (§\ref{sec:res:organizationalStructures}).
Measurement studies show the same dependency at a larger scale.
Wickramasinghe et al.~\cite{conf/imc/wickramasinghe2026} found that managed infrastructure providers drive PQ-TLS deployment while owner-managed domains lag behind, and Yuan et al.~\cite{conf/ase/yuan2026} found key libraries that offer their dependents no way to migrate.
Zelenovic et al.~\cite{zelenovic2026post} reported a similar dependence on suppliers' roadmaps.
Our results add the view from inside the organizations.
Dependencies ran in both directions, as customers demanded PQC from the same organizations that waited for their own vendors.
Implementations and standards mattered as well.
Many participants used only NIST-standardized algorithms, and a few benchmarked libraries before choosing one (§\ref{sec:res:migrationToPQC}).
This is in line with Haney et al., who documented how organizations that develop cryptographic products perceive NIST standards and validation programs~\cite{haney2018mindsets}, and with Huaman et al., who found that implementing a standard well relies on reference implementations and test vectors~\cite{conf/usenix/huaman2024}.
Toruan et al.~\cite{conf/usec/toruan26} found usability limitations in current PQC library APIs, which may further slow the step from a standard to a deployed product.

\boldparagraph{Misconceptions in Organizations (RQ2)}
Kunde et al.~\cite{conf/eurousec/kunde2024} documented misconceptions about PQC among security experts.
Our participants described what such misconceptions do within organizations (§\ref{sec:res:facilitators-barriers}).
Some misconceptions increased the perceived urgency, for example, the belief that a quantum computer will break all cryptography.
Others reduced it, such as doubts that quantum computers will ever become a threat or the idea that larger keys for current schemes would be sufficient.
Some participants also observed that the confusion between quantum and post-quantum cryptography was exploited to sell quantum key distribution as a defense.
Rodriguez et al.~\cite{Rodriguez.2026} explored tangible interfaces to explain quantum key distribution to adults.
Our results suggest that decision-makers in organizations first need to understand what PQC is and how it differs from quantum cryptography.

\subsection{Cryptography For An Uncertain Future}
Our results highlight that the uncertainty around PQC stems not only from the unknown feasibility and timeline of quantum computers but also from the unclear security of new algorithms.

\boldparagraph{Uncertainty Increases Through And Concurrent To The PQC Transition}
For many cryptographic algorithms, there is no proof of security. 
Instead, trust relies on an assumption of mathematical hardness, supported by the absence of an efficient solution despite many years of cryptanalytic search for a way to break it~\cite{no-factoring-sec-proof}.
Our participants expressed concern over the lack of extensive cryptanalysis for the new PQC algorithms (cf. §\ref{sec:res:fears}).
They argued that transitioning to them increases uncertainty about security even against traditional adversaries compared to established algorithms like RSA and elliptic curves.
And indeed, in 2022, researchers broke the isogeny-based fourth-round NIST PQC standardization candidate SIKE by efficiently recovering the secret isogeny from the public key on a regular CPU~\cite{castryck2023efficient, nist-4th-round-report}.
While NIST states that the attack does not apply to other isogeny-based schemes~\cite{nist-4th-round-report}, the case highlights the potential for overlooked vulnerabilities in newer, less analyzed schemes.
The concern shifts from the schemes to specific implementations, as demonstrated by our participants discussing a heightened potential for side-channel attacks in implementations of schemes that use cryptographically new mathematical operations, such as floating-point arithmetic (cf. §\ref{sssec:technical-obstacles}).
Hybrid schemes are proposed as a solution to this uncertainty, combining traditional and PQC schemes to provide a lower bound on security defined by the stronger of the two~\cite{giacon2018kem,bindel2019hybrid}.
The use of such hybrid schemes, however, was a topic of debate among our participants, in part due to conflicting regulatory expectations: the EU encourages their use~\cite{eu-pqc-roadmap}, while the NSA's CNSA~2.0 requires national security systems to use PQC schemes exclusively~\cite{cnsa2} (cf. §\ref{sssec:res-regs}).

\boldparagraph{Developments Since Data Collection}
None of our participants mentioned AI-assisted cryptanalysis.
However, after our interviews, the developers of NIST Additional Signatures candidate HAWK withdrew it from the competition after the discovery of a mathematical vulnerability in July 2026~\cite{nist-as-round-3}.
The vulnerability was announced by Anthropic as a discovery made by its frontier AI model, Mythos~\cite{anthropic-hawk, anthropic-announcement}, demonstrating that AI models can accelerate cryptanalysis.
They thus further increase the uncertainty about how long algorithms will remain secure independent of the quantum threat, not only for the new PQC schemes.
In the same announcement, Anthropic described an improved attack on reduced-round AES~\cite{anthropic-announcement}, and Google engineers published working papers on a significant speedup in RSA factorization achieved with the help of DeepMind in November 2026~\cite{deepmind-factorization-theory, deepmind-rsa-1024}.
Although these advances are not yet scientifically peer-reviewed and the attacks are not yet practically relevant to production systems, they can be interpreted as early indicators of possible progress in cryptanalysis of schemes so far believed secure, and contribute to the overall uncertainty about the future of individual cryptographic algorithms.
If AI advancements continue to speed up cryptanalysis, schemes may need to be replaced more often, which strengthens the case for cryptographic agility that we discuss next.

\boldparagraph{The PQC Transition as a Continuous Process Towards Cryptographic Agility}
The overall uncertainty led some of our participants to believe that the transition to PQC might never end, but instead be an ongoing process of adapting to new vulnerabilities and schemes as they appeared (cf. §\ref{sssec:res-timelines}).
We argue that this attitude can lead to sustainable processes for cryptographic agility, with ``done'' being a state of readiness rather than a date.
Our results show that the current PQC transition, as a temporary objective, has positive effects in securing management buy-in and funding for cryptography engineering, helping organizations create cryptography inventories, refactor cryptography systems, and ultimately move closer to cryptographic agility (cf. §\ref{sec:res:Benefits}).
Cryptographic agility, defined as the changeability of cryptographic entities~\cite{journal/ieee/nather2026}, may then be the answer to an ever-changing threat landscape that includes, but is not limited to, a possible quantum threat.

\subsection{Overcoming The Barriers}
We identified several barriers (see §\ref{sec:res:facilitators-barriers}) that must be overcome to successfully migrate to PQC and achieve cryptographic agility.
Our participants mentioned a ``poster child'' to drive PQC within the organization and gather initial momentum, similar to the already established concept of ``security champions''~\cite{gutfleisch2023security,becker_finding_2017,menges_caring_2023,gabriel_selecting_2011,beris_employee_2015,jaatun_care_2021}.
However, we argue that this should be a ``crypto-agility champion'' rather than a ``PQC champion'', and that this role should not be filled for a fixed duration but allocated indefinitely, even after PQC algorithms have been deployed.
It requires support from management to fill this position long-term, but our participants reported varied knowledge across stakeholders in the transitioning process.
Educating the people involved, including regarding the goal of achieving crypto-agility beyond the transition to PQC, remains an ongoing challenge~\cite{ssrn/okunola2025}.

Our participants saw regulations as one main way to convince management to push the transition to PQC.
On the other hand, conflicting or unclear regulations can stall transitions.
We urge regulators to articulate their guidelines in a clear and actionable way.
Leaving technical details to those who must implement them will lead to confusion and uncertainty.
Especially for post-quantum cipher suites, where hybrid solutions exist, it should be made clear what is acceptable, whether there is a grace period, and whether and when a transition to PQC-only is required.
However, regulators should also keep in mind the technical challenges their implementers have to solve.
PQC algorithms incur overhead, e.g., in terms of performance or key sizes.
NIST has issued another call for signature schemes~\cite{nist-as-call} to address some of those constraints.
Regulators should have the foresight to include provisions in their writing that will allow their implementers to switch to standardized algorithms in the future.
At the very least, they should inform their implementers about the likelihood of having to switch algorithms in the future, thereby strengthening the case for crypto-agility.
For the implementers, we propose starting the transition as early as possible and using a multi-pronged approach.
Multiple tasks, such as securing management support, building a crypto inventory, and rolling out changes, can be advanced in parallel.
For example, waiting for regulations to stabilize before building a crypto inventory is unnecessary.
Prototyping the change for an application does not require management buy-in. Instead, it can encourage managers and provide more concrete estimates of transition costs.
To overcome the confusion surrounding PQC, we recommend that educators focus on explaining what PQC is and is not, because the language itself might be a source of confusion for decision-makers.
About half of the participants reported confusion between quantum and post-quantum cryptography, which aligns with the misconceptions described in~\cite{conf/eurousec/kunde2024}, and some say quantum key distribution is being sold as the answer. 
A detailed understanding of mathematics was seen as helpful but not necessary for most. 
Venues and events for practitioners to exchange experience are valuable.
\section{Conclusion}
\label{sec:conclusion}

Our 20 semi-structured interviews with industry practitioners show that the PQC transition is driven less by cybersecurity professionals than by regulations and management, often by a motivated individual, and is hindered by late standards, conflicting regulations, misconceptions, and technical constraints.
Participants found a cryptographic inventory worthwhile even without a cryptographically relevant quantum computer.
We recommend starting the inventory early and maintaining it, as the transition might not end on a set date but rather in broader cryptographic agility.
Regulators should provide structured, actionable guidance, and educators should address misconceptions.
Future work might go beyond Europe and North America, follow the transition, and evaluate tooling.

\bibliographystyle{IEEEtran}
\bibliography{03-references/refs}
\appendix

\section*{Acknowledgments}
\label{sec:acks}
We thank our interviewees for their valuable time and helpful insights.

\subsection*{Ethics \& Data Privacy}
\label{ethics}
Our study was approved by our institutional ethics review board. 
We followed established best practices in human factors research in CS~\cite{dittrich_menlo_2012}. 
We identified the re-identification of our anonymous interview participants as the main risk to their safety and the main ethical challenge in our study. 
To mitigate this risk, we followed the strict European GDPR~\cite{eu_parliament__eu_council_regulation_2016} and implemented the following privacy safeguards: 
(i) All participants were informed of their rights and data processing prior to interviews and gave their explicit consent.
(ii) We transcribed the interviews on our local machines with noScribe. 
We stored copies of transcripts and audio files only on encrypted hard drives within our research institutions.
(iii) The transcripts were pseudonymized.
(iv) We deleted all audio recordings and copies after transcription.
We compensated the participants with \$60 (or the equivalent in EUR at the time of the interview). 

\section*{Availability}
\label{sec:availability} 
To support research transparency and reproducibility, we provide
our study materials at~\cite{zenodo}.
The materials include our interview guide, codebook, demographics questionnaire, invitation email, and
consent form.

\section{Codebook}
\label{section:codebook}
The table below presents a streamlined version of our codebook, containing the main code categories used in the analysis. While support codes, specifically Demographics and Helper Codes, have been excluded, all codes that informed the results are included.

\newpage
\begin{table}[H]
\centering

\begin{threeparttable}
\caption{A simplified version of our codebook - code categories with descriptions.}
\label{tab:codebook}
\footnotesize
    \rowcolors{2}{}{gray!10}

\begin{tabularx}{\columnwidth}{XX}
    \toprule
    \textbf{Code} &
    \textbf{Description} \\
\midrule
\textbf{Discussion about Transition} & \\
\midrule
Threat Model & Threats organizations consider, both in general and from quantum computers. \\
Involvement in the Discussion & How many people in the organization take part in discussions. \\
Objectives of the Discussions & What the internal discussions aim to achieve.\\
Opinions Align/Differ & Points on which participants and colleagues agree or disagree, e.g., hybrid vs. pure PQC, timeline.\\
Stakeholder Knowledge & Level and variability of PQC knowledge among stakeholders. \\
Stakeholders & Groups driving the transition. \\
Topic of the Discussions & Subjects discussed, e.g., action plans, algorithm choice, urgency. \\
Trigger of Discussions & Events, requirements, or sources that started PQC discussions. \\
Who Initiated & Who started the discussion. \\
\midrule
\textbf{Factors that Influence the Transition} & \\
\midrule
Barriers & Obstacles to transitioning, e.g., dependencies, effort, funding, and technical limits. \\
Concerns & Worries that slow or complicate the transition, e.g., business and system constraints. \\
Facilitators & Factors that help the transition, e.g., guidance, regulations, and management buy-in. \\
Knowledge, Sources, Information & Where participants get information and how they rate its quality. \\
\midrule
\textbf{Personal PQC Opinion} & Participants' personal points of view on the topic.\\
\midrule

\textbf{Side Effects of PQC Transition} & \\
\midrule
Benefits & Positive side effects, e.g., crypto inventory, code clean-up, and crypto-agility. \\
Disadvantages & Negative side effects, e.g., cost, complexity, larger keys, and worse performance. \\
Fears & Anxieties about the transition, e.g., mistakes, delays, and not being quantum-safe in time. \\
\midrule
\textbf{Transition Process} & \\
\midrule
Differences to Other Transitions & How this transition compares with earlier ones. \\
Current Status & Where organizations currently stand.\\
Duration So Far & How long the organization has been working on the transition. \\
End Goal & Intended end state, e.g., crypto-agility, compliance. \\
Factors in Choosing Algorithms and Libraries & Criteria for selecting algorithms and libraries, e.g., standards, performance, and support. \\
Steps Taken/Ongoing/Next Steps & Activities already done, under way, or planned.\\
Planned Timeline & Target dates and durations for finishing the transition. \\
Systems to Transition & Systems and protocols to migrate. \\
Triggers to Technical Migration & What leads to starting technical migration, e.g., compliance or the threat model. \\

\bottomrule
\end{tabularx}

\begin{tablenotes}
    \footnotesize
   
\end{tablenotes}
\end{threeparttable}

\end{table}

\end{document}